\documentclass[10pt,journal,letterpaper]{IEEEtran}

\usepackage{amsmath,amssymb,amsfonts}
\usepackage{graphicx}
\usepackage{textcomp}
\usepackage{array}
\usepackage{multirow}
\usepackage{url}
\usepackage[table]{xcolor}

\usepackage[%
    backend=biber,%
    sorting=none,%
    style=ieee,%
    url=false,%
]{biblatex}

\newif\ifreview
\reviewtrue

\usepackage{colortbl}
\usepackage{booktabs}

\usepackage{cuted}

\newcommand{\wideopen}{%
  \noindent\rule{\columnwidth}{0.4pt}\rule{0.4pt}{1ex}\par}
\newcommand{\wideclose}{%
  \noindent\hspace*{\dimexpr\textwidth-\columnwidth\relax}%
  \rule[-1ex]{0.4pt}{\dimexpr1ex+0.4pt\relax}%
  \rule{\columnwidth}{0.4pt}\par}
\newcolumntype{L}[1]{>{\raggedright\arraybackslash}p{#1}}
\newcolumntype{C}[1]{>{\centering\arraybackslash}p{#1}}

\usepackage{algorithmic}

\def\BibTeX{{\rm B\kern-.05em{\sc i\kern-.025em b}\kern-.08em
    T\kern-.1667em\lower.7ex\hbox{E}\kern-.125emX}}
\begin{document}
\title{

Topology-Optimized 3D-Printed  Metasurfaces for Broadband Near-Perfect Absorption

}

\author{Teresa Mengual Chuliá$^{*}$, Marcos Molina O'Brien$^{*}$, Luis Manuel Máñez-Espina, and Ana Díaz-Rubio, \IEEEmembership{Senior Member, IEEE}

\thanks{This work was supported by the Agencia Valenciana de la Innovación (AVI) under the project METASMART, grant INNEST/2022/345, and the European Union under the project METATUNE, grant HORIZON-MSCA-2024-DN-01-01. The work of L. M. Máñez-Espina was supported by Universitat Politècnica de València (PAID-01-23). \textit{(Corresponding author: Ana Díaz-Rubio.)}}
\thanks{Teresa Mengual Chuliá, Marcos Molina O'Brien, Luis Manuel Máñez-Espina, and Ana Díaz-Rubio are with the Nanophotonics Technology Center (NTC), Universitat Politècnica de València, 46022 València, Spain (e-mail: andiaru@upv.es).}
\thanks{$^{*}$Teresa Mengual Chuliá and Marcos Molina O'Brien contributed equally to this work.}
}

\maketitle

\begin{abstract}
This work demonstrates broadband near-perfect microwave absorption in non-grounded dielectric metasurfaces through the topology-optimized spatial distribution of commercially available high-loss and low-loss thermoplastics. Through a progressive design approach, we demonstrate how additional spatial degrees of freedom enable control over the spectral positions and the radiative and dissipative decay rates of  multiple resonant modes, overcoming the limitations of  conventional Huygens absorbers. Eigenmode analysis and  temporal coupled-mode theory provide physical insight into  the mechanisms underlying the enhanced absorption bandwidth. 
The optimized structures outperform homogeneous slabs of  equivalent thickness despite containing less lossy material,  while retaining the possibility of out-of-band transmission.  The proposed designs are directly fabricated through  multi-material fused filament fabrication and experimentally validated, achieving absorption levels around 90\% or higher  over the investigated frequency range from 8.5 to 11.5~GHz.  These results establish a design framework for frequency-selective microwave absorbers compatible with scalable additive manufacturing.
\end{abstract}


\section{Introduction}
\label{sec:introduction}

Metasurfaces, the two-dimensional counterparts of metamaterials, have emerged as a powerful platform for controlling electromagnetic wave propagation using subwavelength structures \cite{yu2014flat,yu2011light}. By engineering their effective response, metasurfaces enable precise manipulation of amplitude, phase, and polarization, leading to a wide range of applications across the electromagnetic spectrum \cite{asadchy2018bianisotropic,glybovski2016metasurfaces}. Among their various functionalities, electromagnetic absorbing metasurfaces have garnered significant attention due to their ability to efficiently suppress reflections and enhance absorption over a wide frequency range. These structures leverage engineered resonances to achieve near-perfect absorption \cite{ra2015thin,watts2012metamaterial,Man19}, making them suitable for applications such as stealth technology (radar cross-section reduction) \cite{ullah2024progression}, electromagnetic compatibility \cite{costa2016theory}, wireless communications \cite{liaskos2018new}, and thermal emission control \cite{chu2024controlling}, where the suppression of unwanted reflections is essential.

Resonant thin absorbers can exploit balanced effective electric and magnetic currents to suppress reflection and transmission. Perfect absorption requires appropriate coupling to the external radiation channels and a balance between radiative and intrinsic losses \cite{tretyakov2016thin}. 
According to the topology employed in their design, these structures can be broadly classified into \textit{absorbing grounded metasurfaces} and \textit{absorbing non-grounded metasurfaces} \cite{alaee2017theory}. Grounded designs incorporate a metallic backing that suppresses transmission and facilitates high absorption efficiency through reflection cancellation. By properly adjusting the properties of the pattern and constitutive materials, full absorption is possible at the resonant frequency of the {structure~\cite{engheta2002thin,diaz2014extraordinary}}. The response of absorbers is typically designed for a {specific angle of incidence}, but the angular response of the absorber can be tailored and even designed for operation at all incident angles \cite{tretyakov2003thin} using a high-impedance surface.

In contrast, non-grounded absorbers omit the metallic layer, allowing partial transmission outside the absorption bands, which makes them attractive for applications that require absorption at specific frequencies while remaining transparent at others. Such absorbers can be implemented using different approaches. One approach consists of replacing the metallic wall with a {frequency-selective surface} (FSS) that acts as a highly reflective surface for some specific frequencies and allows transmission at other frequencies \cite{costa2012frequency}. {Another approach relies on a single array of lossy resonant particles supporting spectrally overlapping electric and magnetic resonances~\cite{ming2017degenerate}, or on engineering the bianisotropic response of the structure~\cite{yazdi2015bianisotropic}.} Depending on the operating frequency, these absorbing metasurfaces {can be implemented using different material platforms}, including fully dielectric configurations that avoid the use of metals \cite{cardin2018role,alvarez2023loss}.

Despite these advances, the design of {thin absorbers} remains a challenging problem. Traditional methodologies are typically based on analytical models or parametric optimization of predefined geometries, which limits the exploration of complex design spaces and restricts the achievable performance when multiple objectives such as ultra-thin profiles, multifrequency operation, angular and polarization insensitivity, and compatibility with low-cost fabrication processes \cite{Man19} must be satisfied simultaneously. 
These limitations motivate the adoption of alternative design methodologies capable of systematically addressing the increasing complexity of modern absorber requirements \cite{ji2023recent, li2022empowering}.
In this context, inverse design techniques based on topology optimization have emerged as a powerful computational framework \cite{jensen2011topology}. Among different inverse design techniques, topology optimization enables the automatic synthesis of material distributions that fulfill predefined electromagnetic objectives without assuming an initial geometry. When combined with full-wave electromagnetic solvers, this approach allows the discovery of highly efficient, compact, and often non-intuitive metasurface designs that would be difficult to achieve using traditional methods \cite{li2022empowering,Rasmus21}.
The practical implementation of such topology-optimized metasurfaces, however, critically depends on fabrication technologies capable of reproducing complex geometries and material distributions.

{At microwave frequencies, additive manufacturing (AM) has emerged as an enabling technology for the realization of electromagnetic devices with complex three-dimensional geometries and spatial distributions of material properties~\cite{calignano2017overview,whittaker2023printing,zhang2026printing}. Among the different AM techniques, fused filament fabrication (FFF), also known as fused deposition modeling (FDM), is particularly attractive for the development of microwave metasurfaces due to its compatibility with commercially available thermoplastics and multi-material fabrication. This process consists of the extrusion and subsequent deposition of molten polymeric filaments under computer numerical control.}

{The electromagnetic properties of thermoplastic filaments can be tailored through the incorporation of functional fillers. In particular, commercially available filaments with significant dielectric losses have been investigated for microwave absorption applications~\cite{pluss2022characterisation}. Recent studies have also explored the use of standard polyethylene terephthalate glycol-modified (PETG)-based composites incorporating carbon nanotubes and magnetic inclusions for broadband microwave absorption~\cite{deng2025machine}. In this context, electrostatic discharge (ESD) thermoplastics, originally developed to prevent the accumulation of static electricity~\cite{rosner2002conductive}, represent a promising material platform for the development of absorbing metasurfaces.}

{The combination of topology optimization and additive manufacturing has already been explored for the realization of microwave devices with complex spatial distributions of dielectric properties. Examples include mechanically reconfigurable electromagnetic devices~\cite{ballew2021mechanically}, dual-material dielectric lenses~\cite{vial2022optimization}, and volumetric structures supporting multiple electromagnetic functionalities~\cite{asgari2026metacrystals}. In the context of electromagnetic absorption, recent studies have demonstrated the potential of combining spatially varying dielectric substrates with lossy conductive resonators to enhance the absorption bandwidth~\cite{passia2025synthesis}.}

{Motivated by these considerations, this work investigates the potential of combining two commercially available thermoplastics with strongly contrasting dielectric permittivities and losses for the realization of microwave absorbers. In contrast to approaches relying on custom composite filaments or additional conductive resonators, the proposed methodology exploits the spatial distribution of the constituent materials to engineer the radiative and dissipative properties of resonant modes. Through a progressive design approach, we demonstrate the potential of topology optimization combined with multi-material FFF to achieve broadband near-unity absorption without a metallic backing.} The paper is structured as follows. Section~\ref{sec:EMproperties} presents the experimental characterization of the electromagnetic properties of the two 3D-printable thermoplastic materials, exhibiting high and low dielectric permittivity, respectively. Section~\ref{sec:design} develops the numerical design of purely dielectric absorbers based on the combination of these materials, including the different optimization strategies considered to enhance the absorption bandwidth. Finally, Section~\ref{sec:Validation} presents the fabrication and experimental characterization of the proposed devices.

\section{Dielectric Properties of Thermoplastic Materials}\label{sec:EMproperties}
{Based on the material contrast strategy described in Section~\ref{sec:introduction}, two commercially available thermoplastic filaments supplied by Raise3D were selected for the absorber design: standard PETG and its electrostatic discharge variant (PETG-ESD)~\cite{raise3d2024petgesd}. The conductive inclusions of PETG-ESD are expected to introduce significant electromagnetic losses at microwave frequencies. Note that the conductivity of the material contributes to the imaginary part of its effective permittivity. In contrast, standard PETG is selected as the low-loss constituent, providing both dielectric contrast and mechanical support.}

\begin{figure*}
    \centering
\includegraphics[width=1\linewidth]{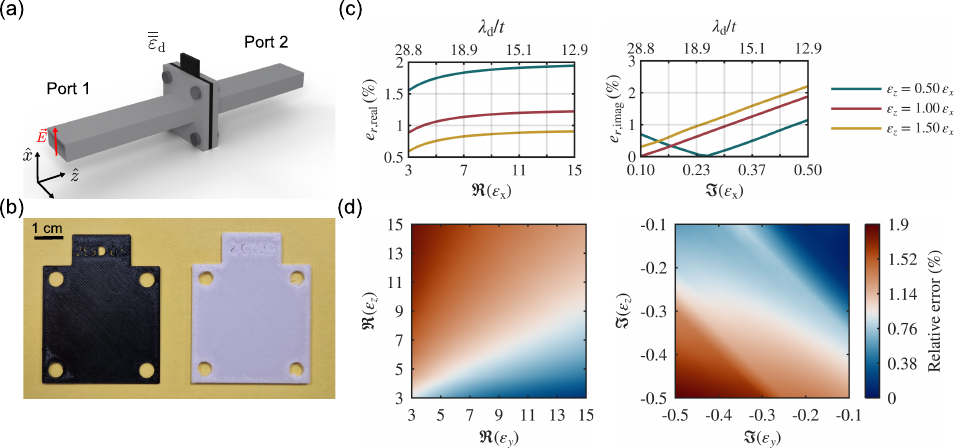}
\caption{Experimental set-up and extraction accuracy assessment for isotropic and anisotropic permittivity characterization. (a) {Measurement setup based on X-band rectangular waveguides (WR-90)}, where the dielectric sample under test is positioned between two waveguide flanges. (b) Photograph of the 3D-printed sample (thickness = 0.6 mm) designed for waveguide characterization. (c) Relative error (\%) in the extraction of the isotropic complex permittivity as a function of the target permittivity and the wavelength-to-thickness ratio in the dielectric medium, $\lambda_{\rm d}/t$. (d) Relative error (\%) in the extraction of the anisotropic complex permittivity component $\varepsilon_x$ for different combinations of $\varepsilon_z$ and $\varepsilon_y$. }
   \label{fig:method_characterization}
\end{figure*}

{A key challenge associated with the use of materials fabricated by FFF is that their effective electromagnetic properties depend not only on their intrinsic material composition but also on the internal structure generated during the layer-by-layer deposition process. In particular, the printing orientation and fabrication parameters may introduce anisotropy in the effective permittivity of the printed material, as previously demonstrated at microwave frequencies~\cite{pluss2022characterisation,hehenberger2024modeling}.}
To systematically characterize the effect of the printing parameters while requiring only small material samples, an open-waveguide characterization method was adopted. In this configuration, the sample is placed between two open-ended waveguides rather than being inserted inside the waveguide, as schematically shown in Fig.~\ref{fig:method_characterization}(a). This approach has been previously developed for the characterization of isotropic dielectric materials~\cite{Xuchen22} and conductive thin layers~\cite{wang2017microwave}. Open-waveguide measurements are possible for electrically thin samples by properly accounting for the radiative contribution of the measurement system.

In general, assuming a nonmagnetic material ($\mu_r=1$), its electromagnetic properties can be described by the permittivity tensor
\[
\bar{\bar{\varepsilon}}_{r} =
\begin{bmatrix}
\varepsilon_{x} & 0 & 0 \\
0 & \varepsilon_{y} & 0 \\
0 & 0 & \varepsilon_{z}
\end{bmatrix}.
\]
In the considered rectangular-waveguide configuration, the electric field is strongly polarized along the $x$ direction, and therefore the characterization aims at retrieving $\varepsilon_x$. However, since the extraction method was originally formulated for isotropic materials, the influence of $\varepsilon_y$ and $\varepsilon_z$ on the retrieved value of $\varepsilon_x$ must be assessed. This analysis allows us to determine whether the different tensor components can be effectively decoupled under the considered measurement conditions and to quantify the error introduced by applying the isotropic extraction method to anisotropic 3D-printed samples.
  To perform this assessment, the open-waveguide measurement setup is modeled in COMSOL Multiphysics\textsuperscript{\textregistered}. Complex permittivity values and sample thicknesses are predefined and assigned to the material under test. The resulting scattering parameters ($S_{11}$ and $S_{21}$), required as inputs to the retrieval algorithm, are processed by the retrieval algorithm to extract the in-plane permittivity ($\varepsilon_{x,\mathrm{ext}}$) and is compared with the in-plane predefined value ($\varepsilon_{x}$) by calculating the percentage relative error ($e_r$) independently for the real and imaginary part of the permittivity as follows:
\begin{equation}
e_{r,\mathrm{real}}(\%) =
\left|
\frac{\mathrm{Re}\{\varepsilon_{x,\mathrm{ext}}\} -
\mathrm{Re}\{\varepsilon_{x}\}}
{\mathrm{Re}\{\varepsilon_{x}\}}
\right|
\times 100
\end{equation}

\begin{equation}
e_{r,\mathrm{imag}}(\%) =
\left|
\frac{\mathrm{Im}\{\varepsilon_{x,\mathrm{ext}}\} -
\mathrm{Im}\{\varepsilon_{x}\}}
{\mathrm{Im}\{\varepsilon_{x}\}}
\right|
\times 100
\end{equation}

We first consider a uniaxial material, with $\varepsilon_x=\varepsilon_y$ and $\varepsilon_z$ allowed to vary independently, and analyze the influence of $\varepsilon_z$ on the extraction of the in-plane permittivity. The analysis is performed considering variations in the real and imaginary parts of all permittivity tensor components of the material,  $\varepsilon_x$, $\varepsilon_y$, and $\varepsilon_z$, which vary within $\Re\{\varepsilon_i\}\in[3,15]$ and $\Im\{\varepsilon_i\}\in[0.1,0.5]$, with $i\in\{x,y,z\}$, and a sample thickness of 0.6~mm. This thickness corresponds to three printed layers and represents the minimum thickness required to obtain mechanically stable samples using the printing process considered in this work.

The results are shown in Fig.~\ref{fig:method_characterization}(c), where the isotropic case, corresponding to $\varepsilon_x=\varepsilon_y=\varepsilon_z$, is included as a reference (red line). As can be observed, the extraction error depends on the sample electrical thickness, {which depends on the relative permittivity of the material}, and on the degree of anisotropy. However, within the electrically thin regime required by the open-waveguide method, the deviation from the isotropic case remains small, {with relative errors of the order of a few percent in the parameter range considered}.

Finally, the analysis is extended to a fully anisotropic medium, {with distinct principal permittivity components}. In this case,
$\varepsilon_z$ is set to the arithmetic mean of $\varepsilon_x$ and
$\varepsilon_y$, and the relative extraction errors in both the real and
imaginary parts of $\varepsilon_x$ are evaluated in Fig.~\ref{fig:method_characterization}(d). The results confirm the
robustness of the extraction method, {with small relative errors over the parameter range considered}. For both the real and imaginary parts,
the extraction error increases with increasing permittivity, with the largest
deviations occurring for the highest values considered. Overall, this analysis confirms the validity of the proposed method for the reliable characterization of the $\varepsilon_x$ component of anisotropic 3D-printed materials.

\begin{figure}
    \centering
\includegraphics[width=1\linewidth]{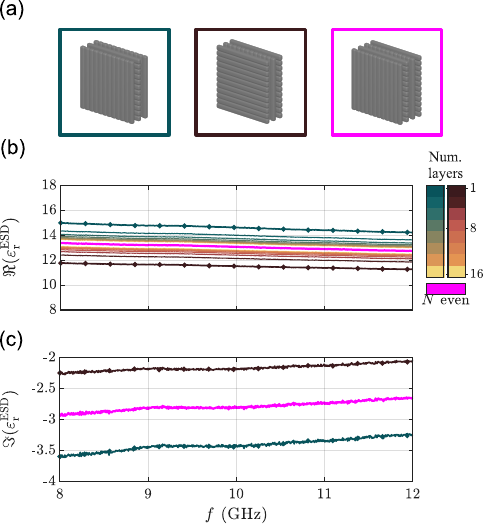}
    \caption{Characterization of PETG-ESD permittivity.
(a) Schematic representation of the printed sample in the $0^\circ$ and $90^\circ$ orientations. {Measured permittivity for three-layer samples and homogenization analysis as a function of the number of alternating layers: (b) real and (c) imaginary parts of the permittivity} with thickness  0.6~mm.}
    \label{fig:er_PETG_ESD}
\end{figure}

Considering the anisotropy introduced by the printing process, an alternating-layer printing strategy is adopted, in which consecutive layers are rotated by $90^\circ$. This configuration {aims to reduce the effective in-plane anisotropy of the printed material}. We first characterize PETG-ESD, which exhibits the highest permittivity and is therefore expected to be more sensitive to printing-induced anisotropy. Samples with a thickness of 0.6~mm, corresponding to three printing layers of 0.2~mm, are fabricated and characterized in the two orientations schematically illustrated in Fig.~\ref{fig:er_PETG_ESD}(a). In the $0^\circ$ configuration, two layers are oriented parallel to the electric-field polarization and one layer perpendicular to it, whereas the $90^\circ$ configuration contains two perpendicular layers and one parallel layer. The complex permittivity is independently extracted for both orientations, with the resulting real and imaginary parts shown by the symbol-marked curves in Figs.~\ref{fig:er_PETG_ESD}(b) and \ref{fig:er_PETG_ESD}(c), respectively. From the permittivity values extracted for the two three-layer configurations, the properties associated with a single layer oriented at $0^\circ$ and $90^\circ$ are retrieved using a volume-averaging model. These values are then used to evaluate the effective permittivity of structures with an increasing number of alternating $0^\circ$/$90^\circ$ layers. As shown in Fig.~\ref{fig:er_PETG_ESD}(b), {for even numbers of layers, both orientations have equal volume fractions, yielding the average in the volume-averaging model. For odd numbers, the difference from this average decreases as the number of layers increases. The average is indicated by the magenta line.} The same procedure is applied to the imaginary part of the permittivity, with the corresponding results shown in Fig.~\ref{fig:er_PETG_ESD}(c). {At the target frequency of 10~GHz, the homogenized relative permittivity of PETG-ESD is approximately $\varepsilon_{r}^{\mathrm{ESD}}(10~\mathrm{GHz}) \simeq 12.80-j2.80$.}

\begin{figure}
    \centering
\includegraphics[width=1\linewidth]{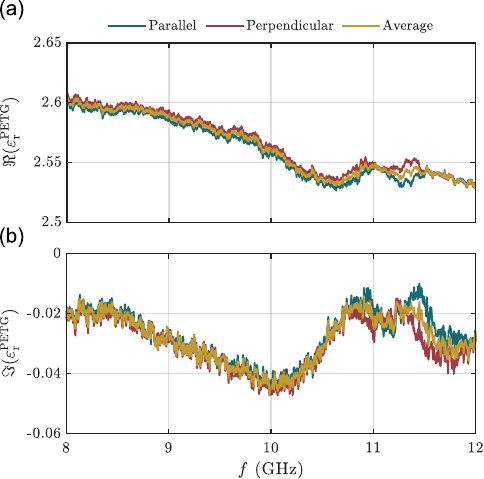}
   \caption{Characterization of PETG permittivity.
(a) Real and (b) imaginary parts of the permittivity measured for samples oriented parallel and perpendicular to the electric-field polarization, together with their average value with thickness 1.5~mm. }
   \label{fig:er_PETG}
\end{figure}

Next, Fig.~\ref{fig:er_PETG} presents the experimental characterization of conventional PETG. The samples have a total thickness of 1.5~mm and are fabricated using 0.25-mm-thick printing layers. The real and imaginary parts of the extracted permittivity are shown in Figs.~\ref{fig:er_PETG}(a) and \ref{fig:er_PETG}(b), respectively, for the $0^\circ$ and $90^\circ$ orientations. As can be observed, PETG exhibits a much weaker anisotropy, with only minor differences between the two orientations, even for a sample thickness of 1.5~mm. Nevertheless, the same homogenization approach is applied, and the values obtained for the two orientations are averaged to determine the effective permittivity used in the following sections. At the target frequency of 10~GHz, the homogenized relative permittivity of PETG is approximately $
\varepsilon_{r}^\mathrm{PETG}(10~\mathrm{GHz}) \simeq 2.56-j0.04.$

\section{Design of a dual-material dielectric absorber}\label{sec:design}

\begin{figure*}
    \centering
\includegraphics[width=1\linewidth]{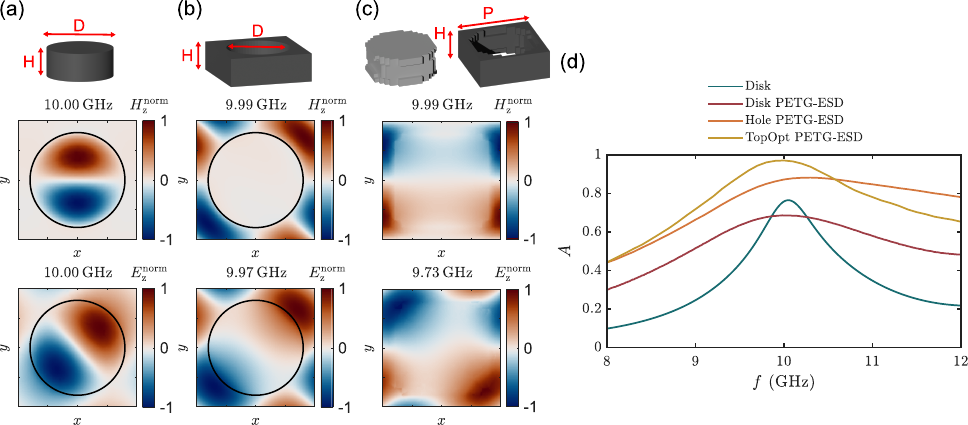}
    \caption{Single-frequency absorber.
Schematic representation and eigenmode analysis of (a) the high-permittivity dielectric disk array (diameter $D=1.19$ cm and height $H=0.50$ cm), (b) a complementary high-permittivity dielectric hole array (diameter $D=1.14$ cm and height $H=0.51$ cm),
(c) a topology-optimized dual-material structure composed of PETG (gray) and PETG-ESD (black), with height $H=0.60$ cm and periodicity $P=1.50$ cm.
(d) Comparison of the absorption spectra for the dielectric disk with optimized losses, {the PETG-ESD disk array, the PETG-ESD hole array}, and the topology-optimized structure combining PETG and PETG-ESD.}
\label{fig:single_frequency}
\end{figure*}

{To assess the potential of combining 3D-printable thermoplastic materials with complementary electromagnetic properties (a high-permittivity, high-loss material and a low-permittivity, low-loss material), we follow a progressive design approach. We first consider conventional single-frequency absorbers based on the combination of electric and magnetic dipolar responses in arrays of subwavelength disks and in a complementary perforated dielectric slab. Starting from these physically driven designs, we investigate parametric optimization and subsequently topology optimization with two materials, using their spatial distribution within the unit cell as an additional design degree of freedom to achieve a target absorption spectrum. Finally, we extend the analysis to multifrequency designs. }

\subsection{{Single-Frequency Perfect Absorber}}

\begin{table*}[!t]
\centering
\caption{Resonance frequencies and quality factors of the
dielectric absorber designs with and without material losses.}
\label{tab:eigenmodes}

\renewcommand{\arraystretch}{1.3}

\begin{tabular}{c l c c c c c c c}
\hline
& \textbf{Design} &
\textbf{Mode} &
\textbf{$f_{\mathrm{lossless}}$ (GHz)} &
\textbf{$Q_{\mathrm{rad}}$} &
\textbf{$f_{\mathrm{lossy}}$ (GHz)} &
\textbf{$Q_{\mathrm{tot}}$} &
\textbf{$Q_{\mathrm{loss}}$} &
\textbf{$\eta$} \\
\hline

\multirow{8}{*}{\rotatebox[origin=c]{90}{\textbf{A. Single-Frequency}}}
& \multirow{2}{*}{Theoretical dielectric disk}
& ED (even) & 10.02 & 64.49 & 10.00 & 13.67& 17.38 & 0.67 \\
& & MD (odd) & 10.04 & 6.54 & 10.00 & 4.60 & 15.49 & 0.83 \\
\cline{2-9}

& \multirow{2}{*}{PETG-ESD dielectric disk}
& ED (even) &  10.00 & 64.65 & 9.83 & 4.65 & 5.02 & 0.27 \\
& & MD (odd) & 10.02 & 6.54 & 9.74 & 2.64 & 4.42 & 0.96 \\
\cline{2-9}

& \multirow{2}{*}{PETG-ESD dielectric hole array}
& ED (even) & 10.17 & 22.48 & 9.99 & 4.30 & 5.31 & 0.62 \\
& & MD (odd) & 10.29 & 4.56 & 9.97 & 2.53 & 5.67 & 0.99 \\
\cline{2-9}

& \multirow{2}{*}{\shortstack[l]{Topology-optimized\\dual-material structure}}
& ED (even) & 10.01 & 12.65 & 9.99 & 5.11 & 8.57 & 0.96 \\
& & MD (odd) & 9.99 & 4.16 & 9.73 & 2.53 & 6.49 & 0.95 \\
\hline

\multirow{7}{*}{\rotatebox[origin=c]{90}{\textbf{B. Broadband}}}
& \multirow{3}{*}{\shortstack[l]{PETG-ESD dielectric\\parametric disk}}
& ED (even) & 10.04 & 8.25 & 9.95 & 3.28 & 5.44 & 0.96 \\
& & MD + EQ (odd) & 9.68 & 8.37 & 9.46 & 3.94 & 7.43 & \multirow{2}{*}{1.00} \\
& & EQ (odd) & 10.15 & 28.50 & 10.05 & 4.14 & 4.84 & \\
\cline{2-9}

& \multirow{4}{*}{\shortstack[l]{Broadband topology-optimized\\dual-material structure}}
& ED (even) & 9.35 & 5.05 & 8.91 & 2.53 & 5.06 & 1.00 \\
& & EQ (odd) & 10.04 & 13.85 & 9.93 & 4.67 & 7.04 & 0.89 \\
\cline{3-9}
& & ED (even) & 10.69 & 8.40 & 10.70 & 4.04 & 7.78 & 1.00 \\
& & MD (odd) & 11.05 & 8.32 & 10.75 & 3.11 & 4.97 & 0.94 \\
\hline

\end{tabular}

\smallskip

\end{table*}








The first design approach relies on the spectral overlap of an electric-dipole (ED) and a magnetic-dipole (MD) resonance at the target frequency of 10~GHz. {For a symmetric non-grounded metasurface, perfect absorption under single-sided illumination can be achieved through degenerate critical coupling, where two resonant modes of opposite symmetry are spectrally degenerate and simultaneously satisfy their respective critical-coupling conditions~\cite{ming2017degenerate}. Consequently, the design requires not only tuning the resonant frequencies but also controlling the balance between radiative and dissipative losses for both resonances.} For this purpose, we consider a periodic array of dielectric disks embedded in air, as schematically illustrated in {Fig.~\ref{fig:single_frequency}(a), thus} neglecting substrate effects. The disk radius and height are used as geometrical degrees of freedom to tune the two resonant responses.

{As a starting point, the disk dimensions are designed considering a lossless dielectric material with $\varepsilon_r=12.90$. An eigenmode analysis of the resulting unit cell reveals the existence of two modes around 10~GHz for a disk diameter of $D=1.19$~cm, a height of $H=0.50$~cm, and a periodicity of $P=1.50$~cm. The corresponding field distributions, shown in Fig.~\ref{fig:single_frequency}(a), identify electric-dipole (ED) and magnetic-dipole (MD) resonances. The lossless eigenmode analysis also reveals markedly different radiative quality factors for the two resonances, as summarized in Table~\ref{tab:eigenmodes}.} 
Considering a non-dispersive dielectric material with a fixed real 
part of the relative permittivity of $\Re(\varepsilon_r)=12.90$, 
a parametric sweep of its imaginary part 
is performed. Increasing the material losses initially enhances 
absorption, which reaches a maximum value of approximately 0.76 
for $\Im(\varepsilon_r)=0.80$.  The corresponding absorption spectrum is shown in Fig.~\ref{fig:single_frequency}(d). {Note that beyond the optimum loss level, the resonances become increasingly damped, reducing the field enhancement within the lossy material and, consequently, the resonant absorption~\cite{cardin2018role,ming2017degenerate}.} For completeness, Fig.~{\ref{fig:single_frequency}}(d)  also includes the absorption spectrum obtained using the experimentally extracted material parameters reported in Section~\ref{sec:EMproperties}, including their frequency dispersion. In all subsequent analyses, the frequency-dependent permittivity 
of both materials, experimentally characterized in 
Section~\ref{sec:EMproperties}, is taken into account.

{According to temporal coupled-mode theory, the absorption 
of a symmetric two-port system supporting two independent 
resonances of opposite symmetry under single-sided 
illumination, neglecting non-resonant absorption, can be 
expressed as~\cite{piper2014total,ming2017degenerate}}
\begin{equation}
    A(\omega)=
    \sum_{n=1}^{2}
    \frac{2\gamma_{\mathrm{rad},n}\gamma_{\mathrm{loss},n}}
    {(\omega-\omega_n)^2+
    (\gamma_{\mathrm{rad},n}+\gamma_{\mathrm{loss},n})^2},
    \label{eq:TCMT_absorption}
\end{equation}
{where $\gamma_{\mathrm{rad},n}$ and 
$\gamma_{\mathrm{loss},n}$ are the radiative and 
dissipative decay rates of the $n$th resonant mode, 
respectively. To quantify how closely each resonance 
approaches the critical-coupling condition, we define 
the normalized modal absorption efficiency as}
\begin{equation}
    \eta_n=
    \frac{4\gamma_{\mathrm{rad},n}\gamma_{\mathrm{loss},n}}
    {(\gamma_{\mathrm{rad},n}+\gamma_{\mathrm{loss},n})^2}
    =
    \frac{4Q_{\mathrm{rad},n}Q_{\mathrm{loss},n}}
    {(Q_{\mathrm{rad},n}+Q_{\mathrm{loss},n})^2}.
    \label{eq:modal_efficiency}
\end{equation}
{This parameter reaches unity under critical coupling. 
For two spectrally degenerate resonances, the total 
absorption at the resonant frequency is given by}
\begin{equation}
    A(\omega_0)=\frac{\eta_1+\eta_2}{2}.
\end{equation}
{Therefore, achieving perfect absorption requires not 
only spectral degeneracy but also simultaneous critical 
coupling of both resonant modes. The modal absorption 
efficiencies of the different designs investigated in 
this work are summarized in Table~\ref{tab:eigenmodes}.}

As an alternative to the dielectric disk array, we consider its complementary
geometry, consisting of a high-permittivity and high-loss dielectric slab
perforated with periodic holes, as illustrated in {Fig.~\ref{fig:single_frequency}(b)}. As previously
reported in the literature, this configuration also supports Mie-type
electric- and magnetic-dipole resonances \cite{yang2020mie,diaz2024broadband}. 
The optimized structure has a hole diameter of $D=1.14$ cm, a height of $H=0.51$ cm, and a periodicity of {$P=1.50$~cm}. Interestingly, although the two configurations support similar resonant responses, their radiative properties differ significantly. {As summarized in Table~\ref{tab:eigenmodes}}, the radiative quality factors of the two modes decrease from $64.65$ and $6.54$ in the disk array to $22.47$ and $4.55$ in the hole array, respectively. {The reduction in the radiative quality factor of the first mode reduces its mismatch with the dissipative quality factor. The two modes exhibit a different balance of radiative and dissipative losses, and the resulting lower total quality factors are consistent with the broader absorption response.} {The normalized absorption efficiency is also consistent with the higher absorption at the target frequency, with 
near-critical coupling in the second mode, while the 
efficiency of the first mode remains nearly unchanged.}
The numerically calculated absorption spectrum
using the experimentally characterized dispersive permittivity of PETG-ESD is shown by the orange curve in {Fig.~\ref{fig:single_frequency}(d)}.

{To overcome the limitations of the conventional geometries in simultaneously controlling the radiative and dissipative losses of both resonances, we resort to topology optimization. Previous studies have demonstrated the potential of combining topology optimization and multi-material additive manufacturing to engineer complex spatial distributions of dielectric properties at microwave frequencies~\cite{vial2022optimization}. Here, this approach is applied to materials with strongly contrasting dielectric losses to provide additional control over both radiative and dissipative decay rates.}

The inverse design is implemented using a density-based approach in the commercial software COMSOL Multiphysics\textsuperscript{\textregistered} \cite{Rasmus21}.  The figure of merit (FOM) is defined to maximize the absorption of the structure or, equivalently, to suppress both the reflection and the transmission of an incident plane wave. To this end, owing to the imposed symmetries, the FOM is reduced to the sum of the reflection and transmission power coefficients for a single polarization: $\mathrm{FOM} =T_{xx}+R_{xx}$, and it is minimized during the optimization. 

The design region is a periodic unit cell with a fixed height of $H = 0.60$ cm and a periodicity of $P = 1.50$ cm. {Mirror symmetry is imposed with respect to the coordinate planes. In particular, symmetry with respect to the midplane normal to $z$ ensures equivalent responses for illumination from either side under equivalent surrounding conditions, and $C_4$  symmetry around the $z$ axis which covers both polarizations.} The region is discretized into voxels with a minimum resolution of $0.80$ mm, each controlled by a density parameter $\rho \in [0,1]$, which is introduced into an interpolation function defined as $\varepsilon_r(\rho ) = \varepsilon_r ^{\mathrm{PETG-ESD}} + \rho ( \varepsilon_r ^{\mathrm{PETG}}-\varepsilon_r ^{\mathrm{PETG-ESD}})$, {which interpolates between PETG-ESD and PETG}. {The realization of inverse-designed dielectric structures using additive manufacturing requires particular attention to the compatibility between the optimized material distribution and the available printing materials~\cite{passia2024systematic}.} To promote the convergence of $\rho$ towards the extreme values (0 and 1), where the design is physically meaningful, the density parameter is passed through a Heaviside projection function
\begin{equation}
    \tilde{\rho} =\frac{\tanh\left(\beta \rho_{\mathrm{th}}\right) + \tanh\left(\beta (\rho - \rho_{\mathrm{th}})\right)}
{\tanh\left(\beta \rho_{\mathrm{th}}\right) + \tanh\left(\beta (1 - \rho_{\mathrm{th}})\right)} ,
\end{equation}
where $\rho_{\mathrm{th}}$ is the projection threshold and $\beta$ controls the sharpness of the projection. $\rho_{\mathrm{th}}$ is fixed to 0.5 and the sharpness $\beta$ is progressively increased following the sequence $\beta = 1, 2, 4, 8, 16, 32$ to promote a nearly binary material distribution in the final iterations. To obtain a fully binary structure, the resulting values of $\tilde{\rho}$ are rounded to 0 or 1. {The optimization is performed using the method of moving asymptotes (MMA)}, with a maximum of 50 iterations for each change in the value of the threshold, and starting with an initial value for the density parameter of $\rho_0=0.5$.

{The resulting structure optimized for maximum absorption at 10~GHz} is shown in Fig.~\ref{fig:single_frequency}(c), where the gray and black regions correspond to PETG and PETG-ESD, respectively. The design resembles the hole array structure of Fig.~\ref{fig:single_frequency}(b), with minor topological changes throughout the structure. The corresponding absorption spectrum, shown in yellow in Fig.~\ref{fig:single_frequency}(d), exhibits near-perfect absorption at the target frequency. As shown by the eigenmode analysis in Fig.~\ref{fig:single_frequency}(c), the algorithm converges to a structure that {supports two resonances with electric- and magnetic-dipole-like field distributions and spectral overlap near the target frequency, similar to the Huygens design.}

{The topology-optimized geometry also modifies the balance between radiative and dissipative losses. In particular, Table~\ref{tab:eigenmodes} indicates a reduced mismatch between the radiative and dissipative quality factors of the first mode compared with the disk and hole arrays. This illustrates how the spatial redistribution of materials with fixed electromagnetic properties can provide additional control over the resonant response.}

\subsection{Broadband Perfect Absorbers}

{In the conventional disk geometry considered previously, the available design degrees of freedom are insufficient to simultaneously satisfy the critical-coupling conditions of the ED and MD resonances for the selected material.} {Volumetric electromagnetic structures offer additional design degrees of freedom for achieving functionalities beyond those accessible with conventional thin metasurfaces~\cite{ballew2021mechanically,asgari2026metacrystals}.} To overcome this limitation, we increase the design freedom by performing a parametric optimization of the disk geometry. In particular, the disk diameter and height are used as optimization parameters, allowing the excitation and spectral arrangement of multiple resonant modes to enhance the absorption response.

The resulting optimized geometry and its absorption spectrum are shown in {Figs.~\ref{fig:broadband_absorbers}(a) and~\ref{fig:broadband_absorbers}(c)}. As can be observed, the optimized design reaches near-unity absorption, with a maximum value {above 0.9 near 10~GHz}, while exhibiting a broader absorption response. In addition, the increased thickness contributes to non-resonant 
absorption by increasing the propagation length within the lossy 
material. This effect is evidenced by the overall increase in 
absorption away from the resonant frequencies. This improvement, however, comes at the expense of an 
increase in the overall thickness of the structure.

To gain further insight into the mechanisms responsible for the 
enhanced absorption, an eigenmode analysis is performed using the 
final dimensions of the optimized structure. The corresponding field 
distributions and complex eigenfrequencies are {shown in Fig.~\ref{fig:broadband_absorbers}(d) for the lossless dielectric.} 
In contrast to the conventional Huygens design, three resonant modes 
are identified within the frequency range from 9.46 to 10.15~GHz. 
The field distributions reveal higher-order resonant patterns, 
{including magnetic field distributions with quadrupolar-like patterns.} 
The contribution of higher-order multipolar resonances to perfect 
absorption in all-dielectric structures has previously been demonstrated 
for spectrally overlapping electric and magnetic quadrupole 
modes~\cite{xu2021all}.

Interestingly, the three resonances exhibit similarly low total 
quality factors, ranging from 3.27 to 4.13. The combination of their 
broad linewidths and small spectral separation results in a substantial 
spectral overlap, providing a physical explanation for the enhanced 
absorption bandwidth. Therefore, rather than relying exclusively on 
the simultaneous excitation of two dipolar resonances, the optimized 
{structure supports multiple resonant modes whose spectral overlap is consistent with the enhanced absorption bandwidth.} {Since the structure now supports three resonances, their absorption efficiencies must be evaluated differently. Two of them share the same symmetry and couple through their common radiative channel, so \eqref{eq:modal_efficiency} no longer applies to them individually, it remains valid only for the resonance of opposite symmetry, $n$.
Here we present a form of the equation for two same-parity modes
{\begin{equation}
    \eta_{mk} = \frac{4\left(\dfrac{Q_{\mathrm{loss},m}}{Q_{\mathrm{rad},m}} + \dfrac{Q_{\mathrm{loss},k}}{Q_{\mathrm{rad},k}}\right)}
    {\left(1 + \dfrac{Q_{\mathrm{loss},m}}{Q_{\mathrm{rad},m}} + \dfrac{Q_{\mathrm{loss},k}}{Q_{\mathrm{rad},k}}\right)^{2}} ,
    \label{eq:modal_efficiency_2}
\end{equation}}
where $m$ and $k$ represent the symmetric pair of odd modes of the broadband PETG-ESD dielectric disk. The expression is obtained by temporal coupled-mode theory and is derived in the Appendix.

{In the optimized structure, the resonances responsible for the high absorption comprise one even mode and two odd modes. Their efficiencies are therefore obtained from \eqref{eq:modal_efficiency} and \eqref{eq:modal_efficiency_2}, respectively, and are summarized in Table~\ref{tab:eigenmodes}. Both efficiencies are close to unity, which accounts for the near-perfect absorption at the target frequency. Beyond the resonant band, the absorption does not decay at lower frequencies owing to non-resonant background losses, which are neglected in the coupled-mode model, nor at higher frequencies, where it is sustained by higher-order modes.}

\begin{figure*}
    \centering
\includegraphics[width=1\linewidth]{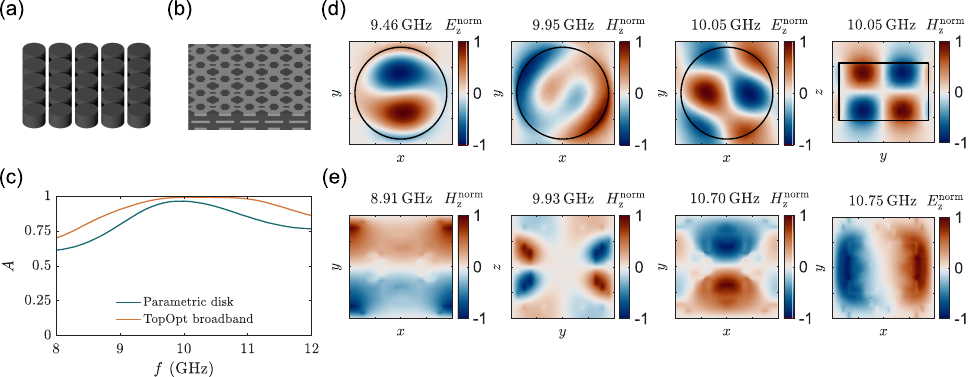}
    \caption{Broadband absorber designs and eigenmode analysis.
(a) Parametrically optimized PETG-ESD disk array with diameter 
$D = 1.41$~cm, height $H = 0.91$~cm, and periodicity $P = 1.6$~cm.
(b) Dual-material topology-optimized structure designed to maximize 
absorption at 9.5 and 10.5~GHz, with height $H = 1.3$~cm and 
periodicity $P = 1.6$~cm.
(c) Comparison of the absorption spectra of the parametrically 
optimized and topology-optimized structures. (d) and (e)
The right-hand panels show the eigenfrequencies and the 
corresponding magnetic ($H_z$) and electric ($E_z$) field 
distributions of the resonant modes supported by (d) the
parametrically optimized disk array and (e) the broadband topology-optimized dual-material structure.}
\label{fig:broadband_absorbers}
\end{figure*}

\begin{figure}
    \centering
\includegraphics[width=1\linewidth]{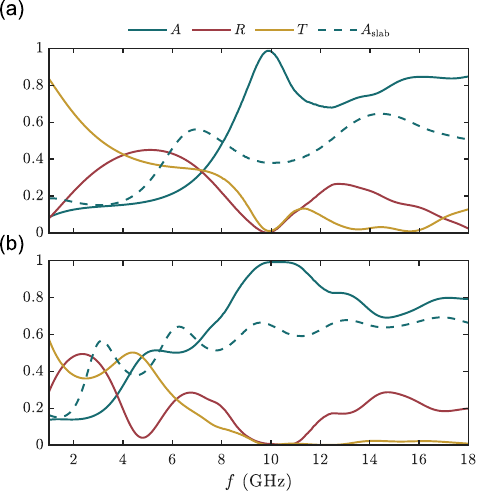}
  \caption{Broadband electromagnetic response of the 
topology-optimized absorbers. Absorption ($A$), reflection ($R$), 
and transmission ($T$) spectra of (a) the single-frequency and 
(b) the broadband dual-material topology-optimized designs. 
The dashed lines ($A_{\mathrm{slab}}$) represent the absorption 
of homogeneous PETG-ESD slabs with the same thickness as the 
corresponding topology-optimized structures.}
\label{fig:broadband_response}
\end{figure}

To obtain a broader absorption response, {the topology optimization is extended to a multifrequency objective}. Using the same FOM, the function is minimized simultaneously at two nearby frequencies with equal weights, namely {9.50 and 10.50~GHz}. However, satisfying a larger number of objectives requires additional degrees of freedom, and a significant increase in the thickness of the design region with respect to the single-frequency design was necessary. In this case, the design region has a height of $H = 1.30$ cm and a periodicity of $P = 1.60$ cm. The structure obtained is shown in Fig.~\ref{fig:broadband_absorbers}(b).

The resulting absorption spectrum is shown in Fig.~\ref{fig:broadband_absorbers}(c), together with that of the parametrically optimized disk. A clear improvement in bandwidth is observed: the topology-optimized structure reaches high absorption at the two target frequencies and maintains it in the intermediate range. As in the parametrically optimized disk, the increased thickness is expected to provide additional degrees of freedom for engineering higher-order resonances. In this case, eigenmode analysis reveals two pairs of opposite-symmetry resonances responsible for the broad absorption peak centered at 10 GHz. The field distributions of the resonant eigenmodes are shown in Fig.~\ref{fig:broadband_absorbers}(e). The total quality factors are again low, ranging from 2.53 to 4.67. The combination of these low quality factors and the distribution of the four resonances over the 8.90 to 11.05 GHz range accounts for the large bandwidth of the absorption peak. In terms of absorption efficiency, both even resonances reach unity or near-unity efficiency, while the odd resonances reach 0.89 and 0.94 efficiency. Equation \eqref{eq:modal_efficiency_2} is not applied here, since it assumes spectrally overlapping same-parity modes, whereas in this case the four modes are separated enough, forming opposite-symmetry pairs and \eqref{eq:modal_efficiency} holds. Eigenmode parameters are summarized in Table~\ref{tab:eigenmodes}.

{The potential of spatially varying dielectric distributions to enhance the absorption bandwidth has also been demonstrated in multilayer metamaterial absorbers incorporating conductive resonators~\cite{passia2025synthesis} on top of a ground plane. In contrast, the proposed approach exploits the losses of one of the constituent thermoplastics to achieve broadband absorption without requiring additional conductive resonators or a metallic backing.}

To further investigate the advantages of the proposed 
topology-optimized absorbers, Fig.~\ref{fig:broadband_response} 
presents the absorption, reflection, and transmission spectra 
of both designs over an extended frequency range. {The permittivity for the extended range is obtained via a least-squares linear regression of the measured data.} For comparison, 
the absorption spectra of homogeneous PETG-ESD slabs with the 
same thickness as the corresponding topology-optimized structures 
are also included (dashed lines). In both designs, the absorption 
within the target frequency range substantially exceeds that of 
the corresponding homogeneous slab, despite the smaller amount 
of lossy material. This comparison demonstrates that the enhanced 
absorption cannot be attributed solely to the overall thickness 
of the structures, but is associated with the engineering of 
their resonant response through the spatial distribution of 
the constituent materials.

An additional advantage of the proposed non-grounded architecture 
is the possibility of enabling transmission outside the designed 
absorption band. This feature is particularly evident in the 
single-frequency design, which exhibits relatively high transmission 
at lower frequencies while simultaneously suppressing reflection 
and transmission around the target frequency. Such a frequency-selective 
response represents an additional degree of functionality compared 
with conventional ground-backed absorbers, for which transmission 
is inherently suppressed.

\section{Additive Manufacturing and Experimental Validation}\label{sec:Validation}

\begin{figure*}
    \centering
\includegraphics[width=1\linewidth]{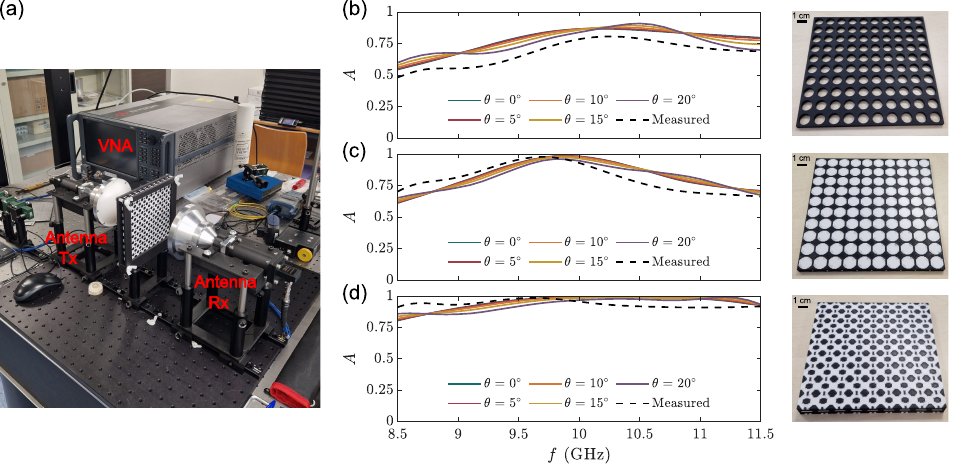}
\caption{Experimental validation of the fabricated metasurface absorbers.
(a) Free-space experimental setup used to characterize the 
electromagnetic response of the fabricated structures. 
(b)--(d) Comparison between the experimentally measured absorption 
spectra (dashed black lines) and numerical predictions for different 
angles of incidence ranging from $0^\circ$ to $20^\circ$ (solid lines) 
for (b) the perforated metasurface, (c) the single-frequency topology-optimized metasurface, and (d) the dual-frequency topology-optimized metasurface. Photographs of the corresponding 3D-printed prototypes are shown next to each absorption spectrum.}
\label{fig:experimental_validation}
\end{figure*}

All designs were sliced using the open-source software PrusaSlicer and fabricated on an Original Prusa XL printer in a dual-toolhead configuration, with nozzle diameters of 0.40~mm. PETG and PETG-ESD were printed at nozzle temperatures of $235\,^{\circ}\mathrm{C}$ and $265\,^{\circ}\mathrm{C}$, respectively. Both the characterization samples and the metasurfaces were fabricated with 100\% infill using a rectilinear pattern in which the printing direction is rotated by $90^\circ$ in consecutive layers, following the alternating-layer strategy described in Section~\ref{sec:EMproperties}. A layer thickness of 0.20~mm was used for the metasurfaces. Each metasurface consists of an array of 10 $\times$ 10 unit cells, resulting in overall dimensions of 15 cm $\times$ 15 cm for both the perforated and the single-frequency topology-optimized metasurfaces, and 16 cm $\times$ 16 cm for the dual-frequency topology-optimized metasurface. Despite these differences, the use of sample holders ensures identical overall dimensions for all configurations in the experimental setup.
The electromagnetic response of the fabricated metasurfaces was 
experimentally characterized using the free-space measurement setup 
{shown in Fig.~\ref{fig:experimental_validation}(a)}. The setup consists of two spot-focusing lens horn antennas (SAQ-103039-90-S1), operating in the X band (8–12 GHz range), connected to 
a Keysight N5247B vector network analyzer (VNA). The transmitting and receiving antennas were placed at distances of 20 cm and 10 cm from the metasurface under test. In this configuration, {an approximately} plane wave was generated with its wavefront perpendicular to the axis connecting the transmitting and receiving antennas, and with linear polarization aligned with the x-axis of the unit cell. The illuminated spot on the sample had an approximate diameter of 6.38 cm (peak to first null), which covers nearly four unit cells along the excitation polarization.
 A calibration and normalization 
procedure was performed to account for the response of the 
measurement system. The reflection coefficient ($S_{11}$) was 
normalized with respect to the response of a perfect electric 
conductor (PEC). The PEC reference consisted of an aluminum plate with the same overall dimensions as the metasurfaces and placed at the same location. The transmission coefficient ($S_{21}$) 
was normalized with respect to the free-space transmission 
measured in the absence of the sample. The unit-cell periodicity is smaller than the wavelength throughout the operating band, preventing the excitation of propagating higher-order diffraction modes. Furthermore, the illuminated spot is confined within the metasurface boundaries, minimizing edge effects and the associated scattering. Under these conditions, the incident power is distributed primarily among specular reflection, specular transmission, and absorption. Therefore, the experimental absorption spectrum is then estimated as
\begin{equation}
    A = 1 -
    \frac{|S_{11}^{\mathrm{sample}}|^2}
    {|S_{11}^{\mathrm{PEC}}|^2} -
    \frac{|S_{21}^{\mathrm{sample}}|^2}
    {|S_{21}^{\mathrm{free}}|^2}.
    \label{eq:experimental_absorption}
\end{equation}
where $S_{11}^{\mathrm{PEC}}$ and $S_{21}^{\mathrm{free}}$ 
are the reference reflection and transmission coefficients, 
respectively. To suppress spurious reflections from surrounding objects (holders) and antenna coupling, the measured frequency-domain data were transformed into the time domain and a time-gating window was applied. The filtered response was then transformed back to the frequency domain before calculating the absorption. Photographs of the fabricated prototypes, together 
with their experimentally measured and numerically calculated 
absorption spectra, {are presented in Figs.~\ref{fig:experimental_validation}(b)--(d)}.

Overall, the experimental results reproduce the main trends predicted 
by the numerical simulations, confirming the progressive improvement 
in the absorption performance achieved through the different design 
strategies. While the single-frequency designs exhibit an absorption 
maximum within a relatively narrow frequency range, the multifrequency 
topology-optimized structure maintains high absorption over a 
substantially broader frequency interval. In particular, the experimentally estimated absorption is around 90\% or higher over the investigated frequency range from 8.50 to 11.50~GHz, 
validating the broadband operation of the proposed dual-material metasurface. 

{Despite this overall agreement, discrepancies between the measured and simulated spectra are observed.} One possible explanation 
for these discrepancies is related to the illumination conditions in 
the experimental setup. The measurements are performed using focusing 
antennas that enable free-space characterization at short distances 
from the sample. Consequently, the incident field cannot be strictly 
described as a normally incident plane wave, but rather as a 
superposition of plane-wave components with different angles of 
incidence.

To assess the potential influence of these illumination conditions 
on the measured absorption spectra, additional numerical simulations 
are performed for incidence angles ranging from $0^\circ$ to 
$20^\circ$. {The angle is varied with respect to the surface normal ($z$ axis) within the $xz$ plane of incidence, for TM polarization, i.e., with the electric field lying in the plane of incidence.} {The results, shown in Figs.~\ref{fig:experimental_validation}(b)--(d)}, provide insight 
into the sensitivity of the different designs to the angular 
distribution of the incident field {and help to assess whether angular sensitivity could contribute to the observed discrepancies. }
The relatively weak angular dependence of the 
multifrequency topology-optimized structure highlights the robustness 
of its broadband absorption response.

\section{Conclusions}

In this work, we have demonstrated the potential of combining 
multi-material additive manufacturing and topology optimization 
for the realization of broadband electromagnetic absorbers. 
The electromagnetic characterization of two commercially available 
thermoplastics, PETG and PETG-ESD, has revealed a strong contrast 
in their dielectric properties, which can be exploited to engineer 
the resonant response of purely dielectric metasurfaces. {An alternating-layer printing strategy has also been introduced to reduce the effective in-plane anisotropy associated with the additive manufacturing process.}

Through a progressive design approach, we have demonstrated that 
the conventional Huygens configuration, based on the spectral 
overlap of electric and magnetic dipole resonances, provides 
limited flexibility to simultaneously control the radiative and 
dissipative properties of both modes. While parametric optimization 
partially overcomes this limitation by enabling the excitation 
of higher-order resonances, topology optimization introduces 
additional degrees of freedom through the spatial distribution 
of the constituent materials. This allows the resonant properties 
to be tailored without modifying the intrinsic material parameters.

{By extending the topology optimization to multiple target frequencies, a broadband absorption response is achieved without modifying the intrinsic properties of the constituent materials.} 
The experimental characterization of the fabricated prototypes 
validates the proposed design methodology, demonstrating absorption 
{levels around 90\% or higher over the investigated frequency range from 8.50 to 11.50~GHz.}  The comparison with homogeneous PETG-ESD slabs of equivalent 
thickness confirms the role of the engineered resonant response 
in enhancing absorption, despite the reduced amount of lossy 
material. Furthermore, the absence of a metallic backing enables 
frequency-selective transmission outside the absorption band.

{These results demonstrate the potential of exploiting commercially available thermoplastics as functional electromagnetic materials through topology optimization. By introducing the spatial distribution of materials with contrasting dielectric properties as a design variable, the proposed methodology provides additional flexibility to engineer resonant absorption. Its combination with multi-material FFF enables the realization of broadband non-grounded microwave absorbers without requiring custom composite filaments or additional conductive resonators.} 

\appendices

\section*{Acknowledgment}
The authors acknowledge the Spanish National Research Council (grant no. PID2024-162261NB-I00 and CNS2024-154715), the Universitat Polit\`ecnica de Val\`encia (grant no.PAID-01-23), and the European Commission (grant 101226375).

\section*{Appendix: Temporal coupled-mode theory for three resonant modes}

We follow the temporal coupled-mode theory of \cite{fan2003temporal}, with time dependence $e^{j\omega t}$. For a resonator with $N$ modes coupled to $M$ ports,
\begin{equation}
    \frac{d\vec a}{dt} = \left(j\Omega-\Gamma_{\mathrm{rad}}-\Gamma_{\mathrm{loss}}\right)\vec a + K^{T}|s_+\rangle,
\label{eq:amplitudes}
\end{equation}
\begin{equation}
    |s_-\rangle = C|s_+\rangle + D\,\vec a. 
\label{eq:ports}
\end{equation}
Here \(\vec a=(a_1,\dots,a_N)^{T}\) holds the mode amplitudes, scaled so
that \(|a_n|^2\) is the energy stored in mode \(n\).
\(\Omega=\mathrm{diag}(\omega_1,\dots,\omega_N)\) holds the resonant
frequencies. \(\Gamma\) is the \(N\times N\) Hermitian matrix of
radiative decay, the decay of the modes through the ports.
\(|s_+\rangle\) and \(|s_-\rangle\) hold the amplitudes of the waves
that enter and leave the \(M\) ports, scaled so that \(|s_{i\pm}|^2\) is
the power carried in port \(i\). \(C\) is the \(M\times M\) scattering
matrix of the direct, non-resonant path. \(K\) and \(D\) are
\(M\times N\) matrices that couple the ports to the modes: \(d_{in}\) is
the coupling of mode \(n\) to port \(i\). Reference \cite{fan2003temporal} treat a
lossless cavity, we add the absorption in the disk with the diagonal
matrix
\(\Gamma_{\mathrm{loss}}=\mathrm{diag}(\gamma_{\mathrm{loss},1},\dots,\gamma_{\mathrm{loss},N})\), as
in ~\cite{piper2014total,ming2017degenerate}.

For the lossless case, energy conservation and time reversal give \cite{fan2003temporal}
\begin{equation}
    K = D,\qquad C D^{*} = -D,\qquad D^{\dagger}D = 2\Gamma . 
\end{equation}

These relations involve the radiative part alone, so \(D\) and
\(\Gamma\) are the same with and without absorption. With \(N=3\) modes
and \(M=2\) ports, \(D\) is \(2\times3\) and
\(\mathrm{rank}\,\Gamma\le 2\): \(\Gamma\) cannot be diagonal with all
\(\gamma_n>0\), and at least two modes couple to each other through the
ports.

The system has a mirror-plane symmetry, so mode decay is equal into the two ports. The direct path is then
\begin{equation}
    C=\begin{pmatrix} r_d & t_d\\ t_d & r_d\end{pmatrix},
\end{equation}

and each mode radiates the same power into both ports,
$|d_{1n}|=|d_{2n}|$. The diagonal of \(D^{\dagger}D=2\Gamma\),
\(|d_{1n}|^2+|d_{2n}|^2=2\gamma_{\mathrm{rad},n}\), gives
\begin{equation}
|d_{1n}|=|d_{2n}|=\sqrt{\gamma_{\mathrm{rad},n}},\quad d_{in}=\sqrt{\gamma_{\mathrm{rad},n}}\,e^{j\theta_{in}} .
\end{equation}

A mode is even if \(d_{2n}=d_{1n}\) and odd if \(d_{2n}=-d_{1n}\).
Column \(n\) of \(CD^{*}=-D\) reads
\(r_d\,d_{1n}^{*}+t_d\,d_{2n}^{*}=-d_{1n}\), which fixes the phase of
the coupling from the direct path:
\begin{equation}
    e^{2j\theta_{1n}}=
    \begin{cases}
    -(r_d+t_d) & \text{even mode},\\
    \;\;t_d-r_d & \text{odd mode}.
    \end{cases} 
\label{eq:parity}
\end{equation}

In the disk we find a system with three modes. We label the two odd modes 1 and 2 and the even mode 3. Then

\begin{equation}
    d_{21}=-d_{11},\qquad d_{22}=-d_{12},\qquad d_{23}=d_{13}.
\end{equation}

With the described radiative decay matrix

\begin{equation}
    \Gamma_{\mathrm{rad}}=
\begin{pmatrix}
    \gamma_{\mathrm{rad},11}   & \gamma_{\mathrm{rad},12}   & \gamma_{\mathrm{rad},13}\\
    \gamma_{\mathrm{rad},12}^* & \gamma_{\mathrm{rad},22}   & \gamma_{\mathrm{rad},23}\\
    \gamma_{\mathrm{rad},13}^* & \gamma_{\mathrm{rad},23}^* & \gamma_{\mathrm{rad},33}
\end{pmatrix},
\end{equation}

the terms off the diagonal of $D^{\dagger}D=2\Gamma$ give the radiative coupling between modes: 

\begin{equation}
\gamma_{\mathrm{rad},12}=\sqrt{\gamma_{\mathrm{rad},1}\gamma_{\mathrm{rad},2}}\ ,\ \gamma_{\mathrm{rad},13}=\gamma_{\mathrm{rad},23}=0 .
\end{equation}

Modes of opposite parity do not couple through the ports
(\(\gamma_{\mathrm{rad},13}=\gamma_{\mathrm{rad},23}=0\)). The two odd modes radiate into the same
channel and couple with strength \(\sqrt{\gamma_{\mathrm{rad},1}\gamma_{\mathrm{rad},2}}\).
From \eqref{eq:amplitudes}, under steady-state excitation, the amplitude of the mode becomes $(j\omega I-j\Omega+\Gamma_{\mathrm{rad}}+\Gamma_{\mathrm{loss}})\,\vec a=D^{T}|s_+\rangle$, where we obtain the mode amplitude expressions.

Inserting the amplitudes in \eqref{eq:ports}, the reflection
\(r=s_{1-}/s_{1+}\) and the transmission \(t=s_{2-}/s_{1+}\) are

\begin{strip}
\wideopen
\begin{equation}
    \begin{aligned}
r={}&r_d+(t_d-r_d)\,
\frac{\gamma_{\mathrm{rad},1}(j\omega-j\omega_2+\gamma_{\mathrm{loss},2})+\gamma_{\mathrm{rad},2}(j\omega-j\omega_1+\gamma_{\mathrm{loss},1})}
{(j\omega-j\omega_1+\gamma_{\mathrm{rad},1}+\gamma_{\mathrm{loss},1})(j\omega-j\omega_2+\gamma_{\mathrm{rad},2}+\gamma_{\mathrm{loss},2})-\gamma_{\mathrm{rad},1}\gamma_{\mathrm{rad},2}}\\
&-(r_d+t_d)\,\frac{\gamma_{\mathrm{rad},3}}{j\omega-j\omega_3+\gamma_{\mathrm{rad},3}+\gamma_{\mathrm{loss},3}},
\end{aligned}
\end{equation}
\begin{equation}
    \begin{aligned}
t={}&t_d-(t_d-r_d)\,
\frac{\gamma_{\mathrm{rad},1}(j\omega-j\omega_2+\gamma_{\mathrm{loss},2})+\gamma_{\mathrm{rad},2}(j\omega-j\omega_1+\gamma_{\mathrm{loss},1})}
{(j\omega-j\omega_1+\gamma_{\mathrm{rad},1}+\gamma_{\mathrm{loss},1})(j\omega-j\omega_2+\gamma_{\mathrm{rad},2}+\gamma_{\mathrm{loss},2})-\gamma_{\mathrm{rad},1}\gamma_{\mathrm{rad},2}}\\
&-(r_d+t_d)\,\frac{\gamma_{\mathrm{rad},3}}{j\omega-j\omega_3+\gamma_{\mathrm{rad},3}+\gamma_{\mathrm{loss},3}}.
\end{aligned}
\end{equation}
\wideclose
\end{strip}

Absorption is defined as $A=1-|r|^2-|t|^2$. The sum and difference of reflection and transmission each keep one parity. C is unitary and symmetric, so its eigenvalues obey $|r_d+t_d|=|r_d-t_d|=1$. With this relation and $|r|^2+|t|^2=\tfrac12\left(|r+t|^2+|r-t|^2\right)$, we define
\begin{equation}
\begin{gathered}
    A = \frac{\eta_{\mathrm{even}}+\eta_{\mathrm{odd}}}{2}, \\
    \eta_{\mathrm{even}} = 1-|r+t|^2, \qquad
    \eta_{\mathrm{odd}} = 1-|r-t|^2,
\end{gathered}
\end{equation}

and using the approximation that $\omega = \omega_1 = \omega_2 = \omega_3$ we obtain
\begin{equation}
    \eta_{\mathrm{even}}=\frac{4\gamma_{\mathrm{rad},3}\gamma_{\mathrm{loss},3}}{(\gamma_{\mathrm{rad},3}+\gamma_{\mathrm{loss},3})^2},
\end{equation}
\begin{equation}
    \eta_{\mathrm{odd}}=\frac{4\gamma_{\mathrm{loss},1}\gamma_{\mathrm{loss},2}\left(\gamma_{\mathrm{rad},1}\gamma_{\mathrm{loss},2}+\gamma_{\mathrm{rad},2}\gamma_{\mathrm{loss},1}\right)}{\left(\gamma_{\mathrm{rad},1}\gamma_{\mathrm{loss},2}+\gamma_{\mathrm{rad},2}\gamma_{\mathrm{loss},1}+\gamma_{\mathrm{loss},1}\gamma_{\mathrm{loss},2}\right)^{2}}.
\end{equation}
Finally, considering $\gamma_i=\omega_i /(2 Q_i)$ we obtain the expression in \eqref{eq:modal_efficiency_2} for two coupled odd modes.

\printbibliography

\end{document}